\documentclass[runningheads]{llncs}
\usepackage[T1]{fontenc}
\usepackage{newtxtext}       % 
\usepackage[varvw]{newtxmath}       % selects Times Roman as basic font
\usepackage{booktabs}
\usepackage{tabularx}

\usepackage{graphicx}
\begin{document}
\title{Deepfake Speech Detection in German: The Effects of Bona Fide Speech Sources and Synthesis Methods}
\titlerunning{Deepfake Speech Detection in German}
% If the paper title is too long for the running head, you can set
% an abbreviated paper title here
%
\author{Adéla Skryjová\thanks{The first two authors contributed equally to this work.}\orcidID{0009-0008-7062-9476}, \\
Lam Pham\textsuperscript{$\star$}\orcidID{0000-0001-8155-7553}, \\
David Fischinger\orcidID{0000-0002-0806-0468} \\
Martin Boyer\orcidID{0000-0002-0765-0829
}}
\authorrunning{A. Skryjová et al.}
% First names are abbreviated in the running head.
% If there are more than two authors, 'et al.' is used.
%
\institute{Austrian Institute of Technology, Austria \\
\email{\{Adela.Skryjova, Lam.Pham, David.Fischinger, Martin.Boyer\}@ait.ac.at}\\}
\maketitle              % typeset the header of the contribution
\begin{abstract}
German-language benchmarks for deepfake speech detection differ in their sources of bona fide speech and in the methods used to generate spoofed utterances. We therefore survey publicly available benchmarks that include German speech and investigate how these differences affect detector performance across speech sources, synthesis methods, datasets, and languages.
To this end, we first train a WavLM-Large-based detector with attentive statistics pooling, cross-entropy loss, and center contrastive loss on the German subsets of ML-DF and CVoiceFake, both separately and jointly. 
We then evaluate the proposed models on diverse datasets and corpus of SCDF, HQ-MPSD, XMAD-Bench, TUDA-De corpus, and RVG1 corpus. 
Through extensive experiments, we identify two key factors in training a generalizable model for deepfake speech detection. First, the training dataset should encompass a diverse range of generator types and bona fide speech sources. Second, the decision threshold for inference should be selected after evaluating the model on different datasets and thoroughly analyzing the equal error rates (EERs) and their corresponding thresholds.

\end{abstract}
\section{Introduction}
\label{intro}
\begin{table*}[!t]
\centering
\caption{Public benchmark datasets for German deepfake speech detection.}
\label{tab:german_datasets}
\footnotesize
\begin{tabularx}{\textwidth}{
  @{}l l l l 
  >{\raggedright\arraybackslash}p{0.19\textwidth}
  >{\raggedright\arraybackslash}X@{}
}
\toprule
\textbf{No.} & \textbf{Dataset} & \textbf{\shortstack{Spoofed\\Utterances}} &
\textbf{\shortstack{Bona fide\\Utterances}} & \textbf{\shortstack{Bona fide\\Source}} &
\textbf{\shortstack{Spoof Generation\\Methods}} \\
\midrule
1 & SpeechFake~\cite{SpeechFake}
  & 20,000 & 0
  & Common Voice~\cite{CommonVoice}
  & \textbf{1 TTS:} Edge-TTS \\
  \hline
\addlinespace
2 & SCDF~\cite{SCDF}
  & 47,200 & 250
  & VoxPopuli~\cite{VoxPopuli}
  & \textbf{2 TTS:} XTTS-v2, F5-TTS\newline
    \textbf{2 VC:} OpenVoice v2, DDDM-VC \\
    \hline
    \addlinespace
3 & ML-DF~\cite{ML-DF}
  & 54,000 & 54,000
  & Multilingual LibriSpeech~\cite{MultiLibrispeech}
  & \textbf{2 TTS:} VITS, ZMM-TTS\newline
    \textbf{2 VC:} LVC-VC, DDDM-VC \\
    \hline
\addlinespace
4 & HQ-MPSD~\cite{HQ-MPSD}
  & 8,241 & 8,241
  & Multilingual LibriSpeech~\cite{MultiLibrispeech}
  & \textbf{1 TTS:} XTTS-v2 \\
  \hline
\addlinespace
5 & CVoiceFake~\cite{CVoiceFake-Full}
  & 199,127 & 40,000
  & Common Voice~\cite{CommonVoice}
  & \textbf{5 VC:} Parallel WaveGAN, Multi-band MelGAN, Style MelGAN,
    Griffin--Lim, WORLD \\
    \hline
\addlinespace
6 & XMAD-Bench~\cite{XMAD-Bench}
  & 9,017 & 9,017
  & Common Voice~\cite{CommonVoice}, M-AILABS~\cite{MAILABS}
  & \textbf{2 TTS:} XTTS-v2, YourTTS (M-AILABS)\newline
    \textbf{5 TTS+VC:} fairseq VITS + OpenVoice. The four M-AILABS
    pipelines pair Tacotron2-DDC or VITS with FreeVC or kNN-VC. \\
    \hline
\addlinespace
7 & ML-ITW~\cite{ML-ITW}
  & 356 & 704
  & Social media platforms
  & Generation methods unspecified \\
\bottomrule
\end{tabularx}
\end{table*}

Advances in text-to-speech (TTS) and voice conversion (VC) have made it possible to generate convincing synthetic speech. These technologies support applications such as speech accessibility and dubbing, but they can also be misused for impersonation, fraud, and disinformation. Deepfake speech detection (DSD) aims to distinguish bona fide speech from spoofed speech. As research on DSD has focused heavily on English and Chinese~\cite{Pham_2025_survey}, how detectors generalize across German-language benchmarks remains an open question.

Public benchmarks for German DSD differ in both their spoof generation methods and their sources of bona fide speech. For example, Multilingual LibriSpeech (MLS)~\cite{MultiLibrispeech} contains audiobook narration, whereas Common Voice (CV)~\cite{CommonVoice} contains short prompts read by volunteers under varied recording conditions. Such differences can affect the characteristics of both bona fide and spoofed utterances. As a result, a detector evaluated on a new dataset faces two distinct problems: (1) the classes may be harder to separate, and (2) a decision threshold that works on one dataset may yield poor performance on another even when the classes remain well separated.

In this work, we review public benchmarks for German DSD and evaluate a detector based on the pre-trained WavLM-Large model~\cite{WavLM}.
The detector combines single-head attentive statistics pooling with a training objective that uses cross-entropy and center contrastive loss~\cite{Attentive_Statistics_Pooling,centercontrastiveloss}. 
We train the same architecture on ML-DF~\cite{ML-DF}, CVoiceFake~\cite{CVoiceFake-Full}, and their combination. To examine performance across bona fide sources while holding the generator fixed, we compare speech generated by XTTS-v2 using bona fide speech from MLS and Common Voice. We then assess generalization to other German benchmarks, analyze performance by generator category, and evaluate cross-language transfer under matched source and generator conditions.

Our experiments highlight two factors that shape detection performance:
\begin{itemize}
    \item \textbf{Speech sources and synthesis methods.} Different generators and sources of bona fide speech can produce different distributions of spoofed speech. Assessing robustness therefore requires evaluation across datasets, speech sources, and generators.

    \item \textbf{Decision threshold.} We apply a single fixed threshold at inference time. Reporting the EER and its corresponding threshold for each test dataset and generator helps us assess whether one threshold is suitable across conditions.
    %Additionally, the closer 0.5 the optimal threshold value is , the more model separate bonafide and spoofing distribution.
    %\textcolor{purple}{NOTE: I have a concern about the last sentence. If I understand correctly, a model can separate classes well even when the optimal threshold is far from 0.5, but the closer the optimal threshold is to 0.5, the better the model is calibrated.}
\end{itemize}

%Training on both datasets yields an AUC of 0.99 and equal error rates of 0.04--0.05 on three held-out German benchmarks. A lower threshold selected using bona fide validation scores improves accuracy on these benchmarks, but yields little improvement on ML-ITW, where the classes are less separable. In the matched CVoiceFake evaluation, the German-trained detector achieves 96--99\% accuracy on English, French, Italian, and Chinese using the default threshold. Together, these findings show that strong class separation can carry across datasets and languages, while the suitability of a fixed decision threshold depends on the evaluation conditions.

\section{Deepfake Speech Detection Datasets in German}
\label{dataset}

As described in Section~\ref{intro}, we first survey benchmark datasets for German deepfake speech detection (DSD). Table~\ref{tab:german_datasets} summarizes seven publicly available datasets that include German speech. These datasets differ in size, in the sources of bona fide speech, and in the methods used to generate spoofed utterances.

The generation methods fall into three categories: text-to-speech (TTS), voice conversion (VC), and pipelines that combine TTS and VC (TTS+VC). SCDF~\cite{SCDF} and ML-DF~\cite{ML-DF} each use four generators, two TTS and two VC. CVoiceFake~\cite{CVoiceFake-Full} uses five VC generators, while XMAD-Bench~\cite{XMAD-Bench} uses two TTS generators and five hybrid TTS+VC pipelines. Each of the remaining datasets reports a single TTS generator, except for ML-ITW~\cite{ML-ITW}, which collects speech from social media platforms and does not specify the generation methods.

In terms of the number of utterances, only ML-DF~\cite{ML-DF}, HQ-MPSD~\cite{HQ-MPSD}, and XMAD-Bench~\cite{XMAD-Bench} contain equal numbers of bona fide and spoofed utterances. CVoiceFake~\cite{CVoiceFake-Full} contains the largest number of spoofed utterances (199,127), alongside 40,000 bona fide utterances.
The bona fide German speech comes from two broad groups of sources. The first includes Multilingual LibriSpeech (MLS)~\cite{MultiLibrispeech}, M-AILABS~\cite{MAILABS}, and VoxPopuli~\cite{VoxPopuli}. MLS and M-AILABS contain primarily read audiobook speech. The MLS recordings feature relatively long utterances and a consistent reading style. VoxPopuli adds formal speech recorded during European Parliament proceedings. 
The second group consists of Common Voice (CV)~\cite{CommonVoice}, in which volunteers read short prompts. These recordings vary more widely in speaker accents and recording conditions, including background noise.

The above observations indicate clear differences between the two groups of bona fide sources. 
These differences may affect the distribution of spoofed speech, making it difficult to assess how well detectors generalize across speech sources.
We therefore select the ML-DF and CVoiceFake datasets to train our proposed model. ML-DF is derived from Multilingual LibriSpeech, which contains clean audiobook recordings, whereas CVoiceFake is derived from Common Voice, which contains short sentences read by diverse speakers under varying recording conditions.
We use the remaining datasets for two-class testing, with the exception of SpeechFake, which contains no bona fide utterances.

%We summarize the publicly available datasets for the DSD task that include German-language data in Table~\ref{tab:german_datasets}. The datasets differ considerably in size, in the types of generators (TTS, VC, or TTS combined with VC), and in the source of bonafide speech. Most of these datasets draw their bonafide speech from either Multilingual LibriSpeech (MLS)~\cite{MultiLibrispeech} or Common Voice (CV)~\cite{CommonVoice}. MLS is a collection of audiobook recordings read by volunteer narrators, consisting of longer utterances with a consistent reading style. In contrast, Common Voice is a collection of short sentences read and recorded by a large and diverse pool of volunteers, covering a wider range of speakers, accents, and recording devices. It therefore better reflects real-world variability in speakers and recording conditions.

\begin{figure}[htbp]
\centering
\includegraphics[width=\textwidth]{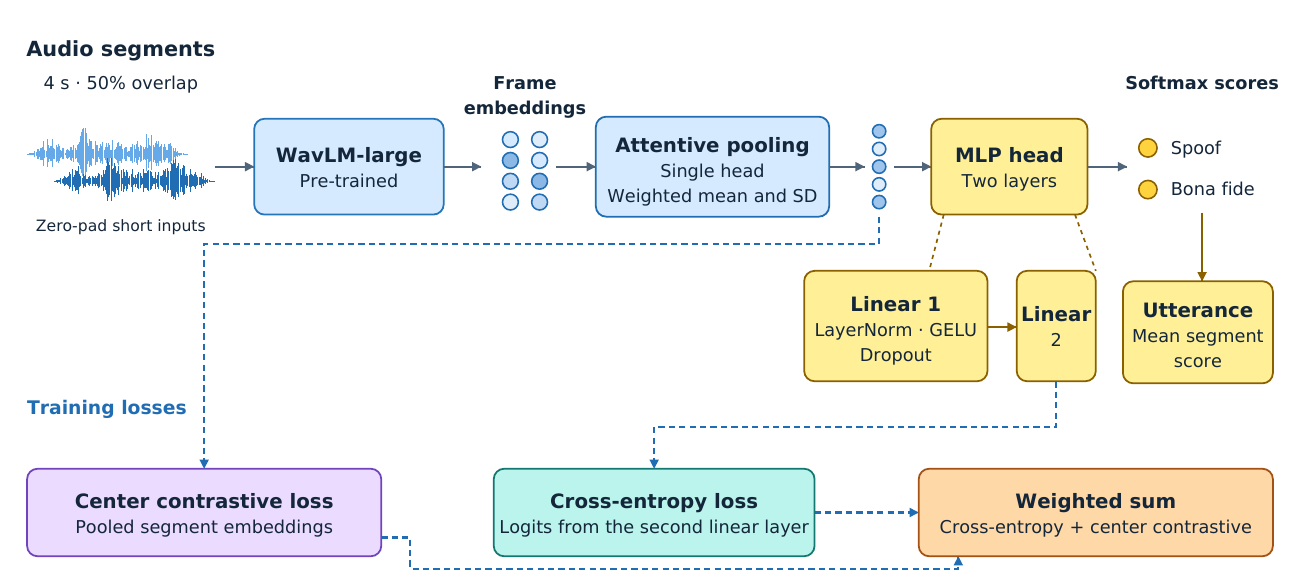}
\caption{Model architecture and loss functions used during training.}
\label{fig:model_architecture}
\end{figure}
\section{Proposed Deep Learning Model for Deepfake Speech Detection}
\label{model}

\subsection{Proposed Network Architecture}

The proposed model, as shown in Fig.~\ref{fig:model_architecture}, processes each input utterance in 4-second segments with 50\% overlap. Utterances shorter than 4 seconds are zero-padded to 4 seconds and processed as a single segment.

We use the pre-trained WavLM-Large model~\cite{WavLM} as the feature extraction backbone. WavLM uses self-supervised learning on large amounts of unlabeled speech to learn general-purpose speech representations. Recent comparative studies rank WavLM among the best-performing pre-trained models for deepfake speech detection (DSD)~\cite{Ali_2025,Pham_2026,Combei_2024}.

The WavLM-Large model maps each segment to a sequence of frame-level embeddings. Single-head attentive statistics pooling~\cite{Attentive_Statistics_Pooling} computes the attention-weighted mean and standard deviation across frames and concatenates them into a single segment-level embedding. A multilayer perceptron (MLP) head with two linear layers takes this embedding as input and predicts whether the segment is bona fide or spoofed.

At inference time, we average the prediction scores across all 4-second segments of each utterance to obtain a single utterance-level score. We use these scores to make the final classification decisions and compute all evaluation metrics at the utterance level.

\subsection{Multiple Loss Functions and Training Strategy}
We train the proposed model with a weighted sum of two loss functions applied at different stages of the architecture (Fig.~\ref{fig:model_architecture}). The binary classification cross-entropy loss, $\mathcal{L}_{1}$, is computed from the logits of the MLP head. The center contrastive loss, $\mathcal{L}_{2}$~\cite{centercontrastiveloss}, is applied to the pooled segment embeddings. It contrasts each embedding with the dynamically updated centers of the bona fide and spoofed classes, encouraging embeddings to cluster around their own class center and move away from the other class center. The training objective is
\begin{equation}
    \mathcal{L} = \alpha\,\mathcal{L}_{1} + \beta\,\mathcal{L}_{2},
    \label{eq:loss}
\end{equation}
where $\alpha$ and $\beta$ weight the cross-entropy and center contrastive losses, respectively.

We train for 10 epochs using AdamW~\cite{AdamW} with a fixed learning rate of $10^{-5}$. During the first five epochs, we fine-tune WavLM and assign equal weights to the two losses ($\alpha = \beta = 0.5$). During the final five epochs, we freeze WavLM and increase the weight of the cross-entropy loss ($\alpha = 0.7$, $\beta = 0.3$). For evaluation, we select the checkpoint with the highest validation accuracy across all 10 epochs. We use the same architecture and training procedure for all models trained in this study.

\section{Experimental Results and Discussion}

\begin{table}[htbp]
\caption{Training datasets for models M1-MLS, M2-CV, and M3-MLS\&CV (utterance counts include validation data).}
\label{tab:training_sets}
\centering
\footnotesize
\setlength{\tabcolsep}{5pt}
\begin{tabular}{c l l r r}
\hline
 & & & \multicolumn{2}{c}{\textbf{Utterances}} \\
\cline{4-5}
\textbf{Model} & \textbf{Training dataset(s)} & \textbf{Speech source} & Bona fide & Spoof \\
\hline
M1-MLS & ML-DF              &  LibriSpeech (MLS)~\cite{MultiLibrispeech}      & 54,000 & 54,000 \\
\hline
M2-CV & CVoiceFake         & Common Voice (CV)~\cite{CommonVoice}       & 40,000 & 199,127 \\
\hline
M3-MLS\&CV & ML-DF + CVoiceFake &  LibriSpeech (MLS)~\cite{MultiLibrispeech} \&  & 94,000 & 253,127 \\
& &Common Voice (CV)~\cite{CommonVoice}  &&\\
\hline
\end{tabular}
\end{table}
\subsection{Experimental Settings}
\label{exp_set}

As mentioned in Section~\ref{dataset}, the ML-DF and CVoiceFake datasets are used to train the detection model.
We train the proposed model from Section~\ref{model} with three different training protocols, summarized in Table~\ref{tab:training_sets}.
In the first protocol, we train the model only on ML-DF, which draws on audiobook recordings from MLS.
In the second protocol, we train the model only on CVoiceFake, which draws on recordings from Common Voice made under diverse acoustic conditions.
In the third protocol, we train the model on both datasets.
We refer to the resulting models as M1-MLS, M2-CV, and M3-MLS\&CV, respectively.

For the ML-DF dataset, we use the original train, test, and dev subsets provided by the dataset authors~\cite{ML-DF}.
The train and test subsets are used for training and the dev subset for validation. These subsets are speaker-disjoint by design. 
For CVoiceFake, which provides no such split, 10\% of the utterances are randomly held out for validation, stratified by label. 
Each model is validated using the held-out portion of its corresponding training dataset. 
For M3-MLS\&CV, the validation set combines the dev subset of ML-DF and 10\% of CVoiceFake.

We use SCDF, HQ-MPSD, and XMAD-Bench for cross-dataset testing.
Model performance is evaluated using four metrics: accuracy (Acc), F1 score, area under the ROC curve (AUC), and equal error rate (EER).

\subsection{Results and Discussion}

\begin{table}[htbp]
    \caption{Performance on the two XTTS-v2 test sets. Accuracy and F1 are computed at a threshold of 0.5. Parentheses indicate the EER threshold.}
    \label{tab:xtts_results}
    \centering
    \small
    \setlength{\tabcolsep}{4pt}
    \begin{tabular}{c l c c c c}
        \hline
        \textbf{Model} & \textbf{Test data} & \textbf{Acc}$\uparrow$ & \textbf{F1}$\uparrow$ & \textbf{AUC}$\uparrow$ & \textbf{EER {\scriptsize (threshold)}}$\downarrow$ \\
        \hline
        M1-MLS & XTTS-v2-MLS & 0.50 & 0.02 & 0.76 & 0.30 \scriptsize ($6\times10^{-5}$) \\
           & XTTS-v2-CV  & 0.90 & 0.89 & 0.99 & 0.05 \scriptsize ($1.9\times10^{-3}$) \\
        \hline
        M2-CV & XTTS-v2-MLS & 0.51 & 0.05 & 0.51 & 0.50 \scriptsize ($4\times10^{-5}$) \\
           & XTTS-v2-CV  & 0.51 & 0.10 & 0.74 & 0.32 \scriptsize ($4\times10^{-5}$) \\
        \hline
        M3-MLS\&CV & XTTS-v2-MLS & 0.56 & 0.21 & 0.99 & 0.04 \scriptsize ($1\times10^{-4}$) \\
                   & XTTS-v2-CV  & 0.73 & 0.62 & 0.98 & 0.07 \scriptsize ($1\times10^{-4}$) \\
        \hline
    \end{tabular}
\end{table}
\subsubsection{Effect of the Bona Fide Speech Source in German}

To examine the effect of the bona fide speech source, we evaluate M1-MLS, M2-CV, and M3-MLS\&CV on speech generated by XTTS-v2, a synthesizer unseen during training.
We use HQ-MPSD and the XTTS-v2 subset of XMAD-Bench. We refer to the MLS-based and CV-based test sets as XTTS-v2-MLS and XTTS-v2-CV, respectively.

\begin{figure}[!t]
    \centering
    \includegraphics[width=\textwidth]{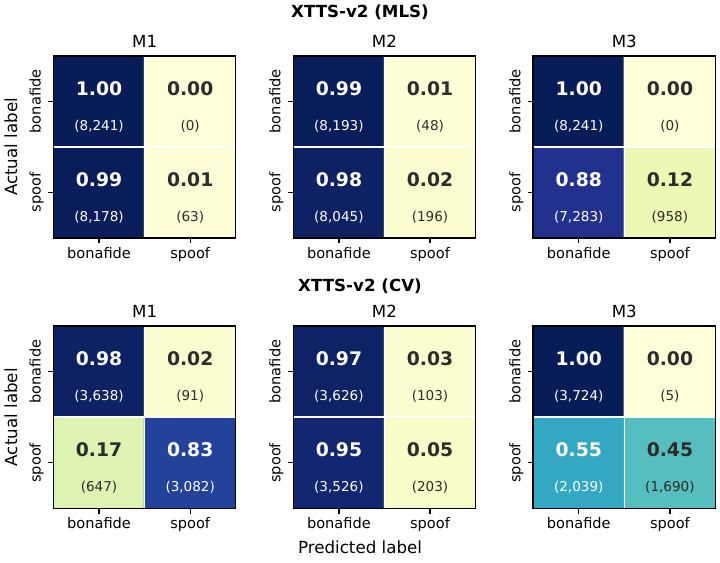}
	\Description{Six confusion matrices for models M1, M2 and M3 on XTTS-v2 test sets, each evaluated on a test set generated from MLS and on one generated from CV. Model M1: for the MLS-based test set, all 8,241 bona fide utterances are classified as bona fide, while 8,178 spoof utterances are also classified as bona fide and only 63 are detected as spoof; for the CV-based test set, 3,638 bona fide utterances are correctly classified and 91 are misclassified as spoof, while 3,082 spoof utterances are correctly detected and 647 are misclassified as bona fide. Model M2: for the MLS-based test set, 8,193 bona fide utterances are correctly classified and 48 are misclassified as spoof, while 8,045 spoof utterances are misclassified as bona fide and only 196 are detected; for the CV-based test set, 3,626 bona fide utterances are correctly classified and 103 are misclassified as spoof, while 3,526 spoof utterances are misclassified as bona fide and only 203 are detected. Model M3: for the MLS-based test set, all 8,241 bona fide utterances are correctly classified, while 7,283 spoof utterances are misclassified as bona fide and 958 are detected; for the CV-based test set, 3,724 bona fide utterances are correctly classified and 5 are misclassified as spoof, while 2,039 spoof utterances are misclassified as bona fide and 1,690 are detected.}
    \caption{Confusion matrices for detecting models (columns, left to right) on XTTS-v2 test sets generated from MLS (top row) and CV (bottom row). Absolute counts are given in parentheses.}
    \label{fig:cm}
\end{figure}
Table~\ref{tab:xtts_results} reports accuracy, F1, AUC, and EER for all three models on both test sets. Figure~\ref{fig:cm} shows the corresponding confusion matrices at a decision threshold of 0.5.

Although M1-MLS was trained on speech derived from MLS, it performs better on XTTS-v2-CV than on XTTS-v2-MLS. Its accuracy reaches 0.90 on CV but only 0.50 on MLS. The AUC is also higher on CV (0.99 versus 0.76), and the EER is lower (0.05 versus 0.30). Both test sets use the same unseen generator, XTTS-v2.

M2-CV performs poorly on both test sets. The results for M1-MLS and M2-CV suggest that a detector may struggle with an unseen generator even when the training and test sets share the same source of bona fide speech.

M3-MLS\&CV achieves a high AUC and a low EER on both test sets, yet its accuracy and F1 scores are low at the default threshold of 0.5. Accuracy and F1 depend on the selected threshold. AUC measures class separation across thresholds, and the EER corresponds to the point at which the false positive and false negative rates are equal.

For M3-MLS\&CV, the EER threshold is $1\times10^{-4}$ on both test sets. This suggests that many spoofed utterances receive scores below 0.5 even though their scores exceed those of most bona fide utterances.

\begin{figure}[!t]
    \centering
    \includegraphics[width=\textwidth]{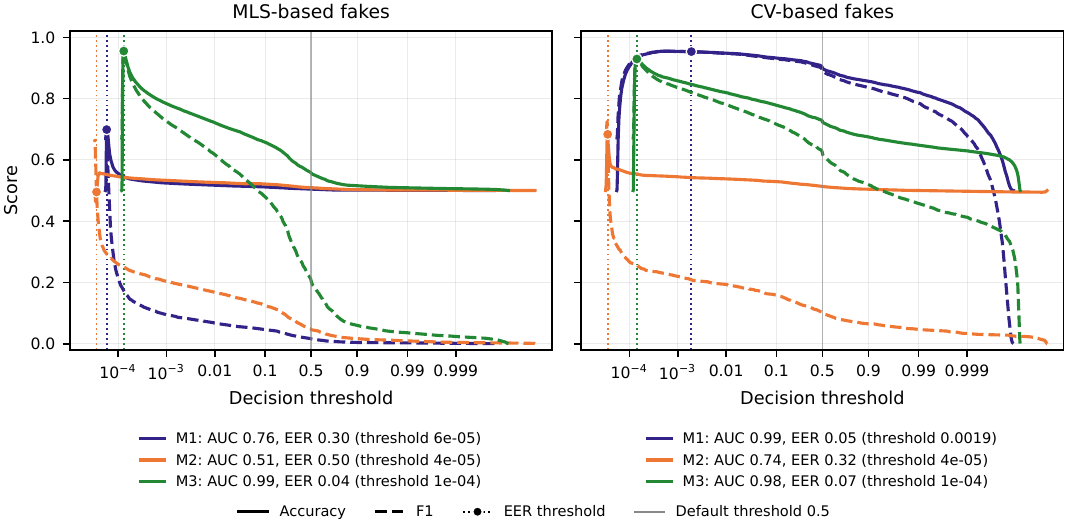}
    \Description{TODO}
    \caption{Accuracy and F1 as functions of the decision threshold. Dots and dotted lines mark each model’s EER threshold. The gray line marks the default threshold of 0.5.}
    \label{fig:threshold_plot}
\end{figure}
We therefore investigate whether lowering the decision threshold improves accuracy and F1 for M3-MLS\&CV. Figure~\ref{fig:threshold_plot} shows how both metrics vary with the threshold. M3-MLS\&CV performs well on both XTTS-v2 test sets at very low thresholds.

The EER threshold for M3-MLS\&CV is similar across the two test sets. Its accuracy and F1 curves also show more consistent performance across sources than those of the other models. One possible explanation is that M3-MLS\&CV was trained on both ML-DF and CVoiceFake, which draw on different sources of bona fide speech.

\begin{table}[!t]
    \caption{Cross-dataset evaluation of M3-MLS\&CV. Acc and F1 use a threshold of 0.5. Acc$_\tau$ and F1$_\tau$ use $\tau=0.0002$.}
    \label{tab:cross-dataset_M3}
    \centering
    \small
    \setlength{\tabcolsep}{4pt}
    \begin{tabular}{l c c c c c c}
        \hline
        \textbf{Test dataset} & \textbf{Acc}$\uparrow$ & \textbf{Acc}$_{\tau}$$\uparrow$ & \textbf{F1}$\uparrow$ & \textbf{F1}$_{\tau}$$\uparrow$ &
        \textbf{AUC}$\uparrow$ & \textbf{EER {\scriptsize (threshold)}}$\downarrow$ \\
        \hline
        \shortstack[l]{SCDF\\{\scriptsize (250 / 47,200)}} & 0.70 & 0.96 & 0.82 & 0.98 & 0.99 & 0.04 \scriptsize ($2\times10^{-4}$) \\
        \shortstack[l]{HQ-MPSD\\{\scriptsize (8,241 / 8,241)}} & 0.61 & 0.87 & 0.21 & 0.85 & 0.99 & 0.04 \scriptsize ($1\times10^{-4}$) \\
        \shortstack[l]{XMAD-Bench\\{\scriptsize (9,017 / 9,017)}} & 0.85 & 0.94 & 0.83 & 0.94 & 0.99 & 0.05 \scriptsize ($1\times10^{-4}$) \\
        %\shortstack[l]{ML-ITW\\{\scriptsize (704 / 356)}} & 0.69 & 0.70 & 0.16 & 0.21 & 0.77 & 0.31 %\scriptsize ($1\times10^{-4}$) \\
        \hline
    \end{tabular}
\end{table}
\subsubsection{Cross-Dataset Evaluation in German}
%As the analysis above, M3 model which was training ML-DF and CVoiceFake datasets outperform M1 and M2 models.
%We therefore use the M3 model to evaluate on the other datasets of SCDF, HQ-MPSD, XMAD-Bench, and ML-ITW.
%As the performance can be varied basing on the threshold value, we evaluate two threshold values of 0.5 and 0.0002.
%As the experimental results show in Table~\ref{tab:cross-dataset_M3},  

M3-MLS\&CV shows the most consistent class separation across the two XTTS-v2 test sets. We therefore evaluate it on the German subsets of SCDF, HQ-MPSD, and XMAD-Bench. 
Given the sensitivity of accuracy and F1 to the decision threshold (Fig.~\ref{fig:threshold_plot}), we evaluate a lower threshold of 0.0002, selected based on the distribution of predicted spoof probabilities for bona fide utterances in the validation set. 
We aim to compare the model performance between the default threshold of 0.5 with a lower threshold of $\tau=0.0002$.
The threshold with the best results is applied for next experiments to examine its generalizability.

As Table~\ref{tab:cross-dataset_M3} shows, lowering the threshold improves both accuracy and F1 on all three datasets. At the lower threshold, accuracy reaches 0.96 on SCDF, 0.87 on HQ-MPSD, and 0.94 on XMAD-Bench.
The corresponding EER thresholds are 0.0002, 0.0001, and 0.0001, respectively. These values are close to the selected threshold of $\tau=0.0002$, which also performs well on benchmarks that include generators other than XTTS-v2.

%the Acc. to 0.87--0.96 on these three datasets. This shows that bonafide samples are tightly concentrated in the score space and that the errors stem mainly from the threshold, not from a lack of discriminative power. Note that SCDF contains only 250 bonafide utterances, so its accuracy is dominated by the spoof class, whereas AUC and EER are less affected by this imbalance.

%ML-ITW behaves differently: its AUC is 0.77 and its EER 0.31, and the lower threshold barely changes accuracy (0.69 to 0.70). Here the limitation is the separability itself, possibly because the recordings were collected from social media with unknown generators and varying recording conditions.

%\textcolor{red}{My question: AUC and EER are calculated from which threshold? If they are from threshold 0.0002 --> please use  $\tau$}

%\textcolor{purple}{If I understand AUC and EER correctly they don’t depend on threshold. AUC is computed over all possible thresholds, and EER shows error at the point where false positive rate = false negative rate. }

\begin{table}[htbp]
    \caption{Accuracy of M3-MLS\&CV by category at thresholds of 0.5 (Acc) and $\tau=0.0002$ (Acc$_\tau$).}
    \label{tab:category}
    \centering
    \small
    \setlength{\tabcolsep}{4pt}
    \begin{tabular}{l c c}
        \hline
        \textbf{Category} & \textbf{Acc}$\uparrow$ & \textbf{Acc}$_{\tau}$ $\uparrow$ \\
        \hline
        Bona fide         & 1.00 & 0.99 \\
        TTS               & 0.32 & 0.85 \\
        TTS+VC            & 0.88 & 0.95 \\
        VC                & 0.98 & 1.00 \\
        \hline
    \end{tabular}
\end{table}

\subsubsection{Performance by Generator Category in German}
The preceding results show that the decision threshold substantially affects classification performance. To determine which categories account for the improvement, we divide the evaluation utterances from SCDF, HQ-MPSD, ML-ITW, and XMAD-Bench into four groups. These comprise bona fide speech and speech generated using TTS, TTS followed by VC (TTS+VC), or VC alone.
Table~\ref{tab:category} reports the fraction of utterances that M3-MLS\&CV correctly classifies in each group at thresholds of 0.5 and 0.0002.

\begin{figure}[htbp]
    \centering
	\includegraphics[width=\textwidth]{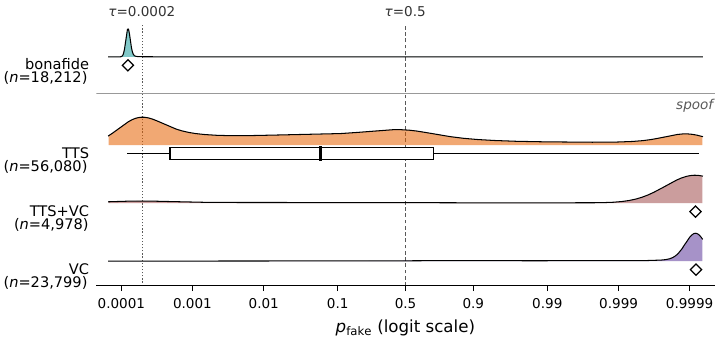}
    \Description{Distribution of the predicted spoof probability on a logit axis from 0.0001 to 0.9999, for four groups of utterances: Bona fide, Spoof TTS, Spoof VC, and Spoof TTS+VC}
    \caption{Distributions of predicted spoof probabilities for bona fide speech and three categories of spoofed speech. The horizontal axis uses a logit scale.}
    \label{fig:pfake_dist}
\end{figure}
At a threshold of 0.5, M3-MLS\&CV correctly classifies nearly all VC utterances (0.98) and most TTS+VC utterances (0.88). It detects only 32\% of TTS utterances, misclassifying the remaining 68\% as bona fide. Accuracy for bona fide speech is 1.00 at the reported precision.

Lowering the threshold to 0.0002 improves detection across all three spoof categories, while accuracy for bona fide speech falls to 0.99. TTS shows the largest improvement, with accuracy rising by 53 percentage points from 0.32 to 0.85.

Figure~\ref{fig:pfake_dist} illustrates why the threshold has a particularly large effect on TTS detection. Predicted spoof probabilities for VC and TTS+VC utterances cluster near one. Scores for TTS utterances span a wider range, with many close to zero, near the distribution for bona fide speech. A lower threshold allows the model to detect more of these low-scoring TTS utterances.

The differences in detection performance are consistent with the imbalance in generator types in the training data. ML-DF contains 27,000 TTS and 27,000 VC utterances, whereas CVoiceFake contributes 199,127 VC utterances and no TTS utterances. As a result, VC accounts for about 89\% of the spoofed utterances in the combined corpus. The sensitivity of TTS detection to the threshold may also help explain why the gains in accuracy and F1 vary across datasets.

\begin{figure}[htbp]
    \centering
    \includegraphics[width=\textwidth]{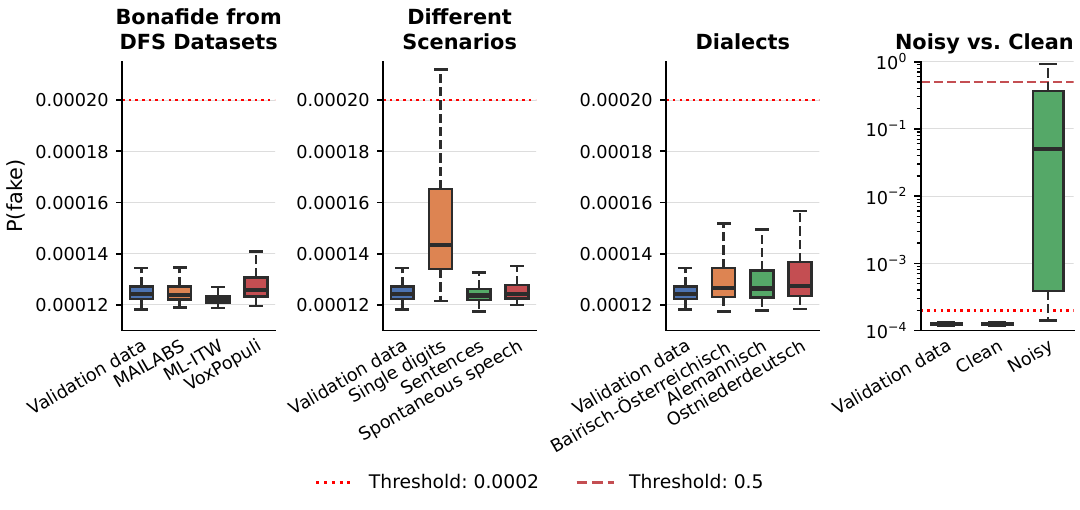}
	\Description{TODO}
    \caption{Predicted spoof probabilities for bona fide German speech across sources, speaking tasks, dialect regions, and recording conditions.}
    \label{fig:bonafide_analysis}
\end{figure}

\subsubsection{Score Distributions Across Sources of Bona Fide Speech}

The lower threshold of 0.0002 improves spoof detection across generator categories and increases accuracy on all three German benchmarks. Because this threshold is close to zero, we examine whether bona fide utterances from additional sources also receive spoof scores concentrated near zero. We consider four factors.

First, we collect the bona fide data from three datasets: M-AILABS audiobooks in XMAD-Bench~\cite{XMAD-Bench}, European Parliament proceedings in SCDF~\cite{SCDF} via VoxPopuli, and social media platforms in ML-ITW~\cite{ML-ITW}.
We aim to evaluate distributions of different bona fide resources from different benchmark datasets proposed for DSD task.
Second, we collect bona fide resource from the Regional Variants of German 1 (RVG1) corpus~\cite{rvg1_clarin_v3}, available through CLARIN.
Given this resource, we compared the different distributions among single digits (20142 audio samples), read sentences (54770 audio samples), and spontaneous speech (1818 audio samples).
Third, we examine regional variation in the same corpus of RVG1 corpus by grouping recordings according to three speaker’s dialect region: Bairisch-Österreichisch (33102 audio samples), Alemannisch (20564 audio samples, and Ostniederdeutsch (8152 audio samples)
Finally, we analyze the effect of background noise by leveraging the bona fide resource from the TUDA-De corpus~\cite{TUDA-De}, comparing clean recordings with recordings made with the microphone placed near a noisy fan.
We have totally 3072 clean speech audio samples and 1024 noise speech audio samples.

Given bona fide resources, we use M3-MLS\&CV to score the bona fide utterances, comparing distributions of these bona fide speech with the distribution of bona fide speech from the validation data (i.e. The validation data is mentioned in Section~\ref{exp_set}).
As the resulting distributions are shown in Fig.~\ref{fig:bonafide_analysis}, it indicates that ,median spoof scores remain below 0.0002 in all conditions except the noisy recording condition. Scores for single digits vary more widely than those for read sentences or spontaneous speech. Recordings made near a noisy fan receive substantially higher spoof scores than clean recordings, increasing the risk of false alarms at the lower threshold.

\begin{table}[htbp]
    \caption{Cross-language evaluation of M3-MLS\&CV. Acc and F1 use a threshold of 0.5. Acc$_\tau$ and F1$_\tau$ use $\tau=0.0002$.}
    \label{tab:cross-language}
    \centering
    \footnotesize
    \setlength{\tabcolsep}{4pt}
    \begin{tabular}{l c c c c c l}
        \hline
        \textbf{Language} & \textbf{Acc}$\uparrow$ & \textbf{Acc}$_{\tau}$$\uparrow$ & \textbf{F1}$\uparrow$ & \textbf{F1}$_{\tau}$$\uparrow$ & \textbf{AUC}$\uparrow$ & \textbf{EER {\scriptsize (threshold)}}$\downarrow$ \\
        \hline
        \multicolumn{7}{l}{\textbf{CVoiceFake}} \\
        %\textit{DE}$^{\dagger}$ & \textit{1.00} & \textit{1.00} & \textit{1.00} & \textit{1.00} & \textit{1.00} & \textit{0.00 \scriptsize (0.79)} \\
        EN & 0.99 & 0.89 & 0.99 & 0.90 & 1.00 & 0.01 \scriptsize (0.59) \\
        FR & 0.96 & 0.90 & 0.96 & 0.91 & 0.99 & 0.04 \scriptsize (0.07) \\
        IT & 0.97 & 0.93 & 0.97 & 0.93 & 1.00 & 0.03 \scriptsize (0.11) \\
        CN & 0.98 & 0.85 & 0.98 & 0.87 & 1.00 & 0.02 \scriptsize (0.23) \\
        \hline
        \multicolumn{7}{l}{\textbf{ML-DF}} \\
        %\textit{DE}$^{\dagger}$ & \textit{1.00} & \textit{1.00} & \textit{1.00} & \textit{1.00} & \textit{1.00} & \textit{0.00 \scriptsize (0.30)} \\
        EN & 0.99 & 0.75 & 0.99 & 0.80 & 1.00 & 0.00 \scriptsize ($3\times10^{-3}$) \\
        FR & 1.00 & 0.99 & 1.00 & 0.99 & 1.00 & 0.00 \scriptsize (0.02) \\
        IT & 1.00 & 1.00 & 1.00 & 1.00 & 1.00 & 0.00 \scriptsize (0.12) \\
        ES & 1.00 & 0.99 & 1.00 & 0.99 & 1.00 & 0.00 \scriptsize (0.95) \\
        \hline
        \multicolumn{7}{l}{\textbf{HQ-MPSD}} \\
        %\textit{DE} & \textit{0.56} & \textit{0.87} & \textit{0.21} & \textit{0.86} & \textit{0.99} & \textit{0.04 \scriptsize ($1\times10^{-4}$)} \\
        EN & 0.58 & 0.88 & 0.28 & 0.89 & 0.99 & 0.03 \scriptsize ($3\times10^{-4}$) \\
        FR & 0.54 & 0.84 & 0.16 & 0.82 & 0.97 & 0.08 \scriptsize ($1\times10^{-4}$) \\
        IT & 0.54 & 0.82 & 0.15 & 0.78 & 0.97 & 0.07 \scriptsize ($1\times10^{-4}$) \\
        ES & 0.55 & 0.88 & 0.19 & 0.87 & 0.96 & 0.09 \scriptsize ($2\times10^{-4}$) \\
        \hline
        \multicolumn{7}{l}{\textbf{XMAD-Bench}} \\
        %\textit{DE} & \textit{0.84} & \textit{0.93} & \textit{0.81} & \textit{0.93} & \textit{0.98} & \textit{0.06 \scriptsize ($1\times10^{-4}$)} \\
        EN & 0.77 & 0.78 & 0.71 & 0.82 & 0.97 & 0.07 \scriptsize ($5\times10^{-4}$) \\
        ES & 0.80 & 0.93 & 0.75 & 0.92 & 0.98 & 0.07 \scriptsize ($2\times10^{-4}$) \\
        CN & 0.88 & 0.90 & 0.87 & 0.90 & 0.99 & 0.05 \scriptsize ($2\times10^{-3}$) \\
        RO & 0.85 & 0.96 & 0.83 & 0.96 & 0.99 & 0.04 \scriptsize ($2\times10^{-4}$) \\
        \hline
%        \multicolumn{7}{l}{\textbf{ML-ITW}} \\
%        \textit{DE} & \textit{0.69} & \textit{0.70} & \textit{0.16} & \textit{0.21} & \textit{0.77} & \textit{0.31 \scriptsize ($1\times10^{-4}$)} \\
%        EN & 0.82 & 0.68 & 0.06 & 0.41 & 0.68 & 0.34 \scriptsize ($2\times10^{-4}$) \\ 
%        FR & 0.76 & 0.78 & 0.00 & 0.15 & 0.71 & 0.35 \scriptsize ($1\times10^{-4}$) \\
%        ES & 0.74 & 0.77 & 0.00 & 0.26 & 0.79 & 0.29 \scriptsize ($1\times10^{-4}$) \\
%        CN & 0.68 & 0.74 & 0.44 & 0.69 & 0.80 & 0.26 \scriptsize ($3\times10^{-4}$) \\
%        \hline
    \end{tabular}
\end{table}
\subsubsection{Cross-Language Evaluation}

%\textcolor{red}{TODO: How about the results on ML-ITW and SCDF, these datasets do not have enough languages as XMAD-Bench and HQ-MPSD?}

%\textcolor{purple}{This datasets have enough languages as well, but they contain only a small amount of bonafide samples, so I can’t build balanced evaluation sets of the same size as for the other datasets. But I can evaluate them as well. Would you like me to add this, or keep the cross-language evaluation on the balanced sets only?}

We evaluate M3-MLS\&CV on English (EN), French (FR), Italian (IT), Chinese (CN), Spanish (ES), and Romanian (RO). The languages available for evaluation vary by dataset. For each language, we randomly sample 5,000 utterances, with equal numbers of bona fide and spoofed utterances. Table~\ref{tab:cross-language} reports accuracy, F1, AUC, and EER for each language and dataset.

The effect of lowering the threshold varies across datasets, even for the same language. At 0.0002, accuracy improves for every language evaluated on HQ-MPSD and XMAD-Bench. It declines for all four languages on CVoiceFake and for three of the four languages on ML-DF. For Italian on ML-DF, accuracy remains unchanged at the reported precision.

The EER thresholds for HQ-MPSD and XMAD-Bench are generally closer to 0.0002 than those for CVoiceFake and ML-DF. These results suggest that language alone is insufficient to guide threshold selection. They also raise the question of whether multilingual training could improve generalization across languages and datasets.

\section{Conclusion}

We have just presented proposed model for deepfake speech detection.
By conducting extensive experiments, we indicate two important conclusions.
First, both the source of bona fide speech and the method used to generate spoofed speech influence how well a detector generalizes. 
Detection performance varied across speech sources even when the generator was held fixed.  To improve generalization, training on diverse speech sources and recording conditions, with broad coverage of both text-to-speech and voice conversion methods is necessary.
Second, the choice of decision threshold is equally important. 
A detector can distinguish genuine from spoofed speech well yet miss many spoofs at a fixed threshold. 
Therefore, it is essential to compare EERs and their corresponding thresholds across validation datasets, then testing the selected threshold on unseen sources and generators to assess both missed spoofs and false alarms.

\begin{credits}
\subsubsection{\ackname} This work was supported by the GADMO 2.0 project, co-funded by the European Union’s Digital Europe Programme (DIGITAL) and the Austrian Research Promotion Agency (FFG), under grant agreement No.
101083573.

\subsubsection{\discintname}
The authors have no competing interests to declare that are relevant to the content of this article.

\end{credits}
%
% ---- Bibliography ----
%
% BibTeX users should specify bibliography style 'splncs04'.
% References will then be sorted and formatted in the correct style.
%
\bibliographystyle{splncs04}
\bibliography{refs}
\end{document}